\documentclass[npaper,11pt]{article}
\PassOptionsToPackage{compatibility=false}{caption}
\usepackage{jinstpub}
\usepackage{capt-of}
\usepackage{lineno}
\linenumbers
\graphicspath{{Figures/}}

\title{OBELIX: from sensor design to integration in the Belle~II vertex detector upgrade}

\author[a, *]{R.~Russo}
\author[a]{M.~Babeluk}
\author[a]{T.~Bergauer}
\author[a]{F.~Buchsteiner}
\author[a]{M.~Friedl}
\author[a]{C.~Irmler}
\author[a]{B.~Pilsl}
\author[a]{C.~Schwanda}

\affiliation[a]{Marietta Blau Institute for Particle Physics, Austrian Academy of Sciences, Dominikanerbastei 16, 1010 Vienna, Austria}
\author[b]{L.~Gaioni}
\author[b]{V.~Re}
\author[b]{E.~Riceputi}
\author[b]{G.~Traversi}

\affiliation[b]{Department of Engineering and Applied Sciences, University of Bergamo, Viale Marconi 5, I-24044 Dalmine (BG), Italy}

\author[c]{S.~Giroletti}
\author[c]{L.~Ratti}

\affiliation[c]{Department of Electrical, Computer and Biomedical Engineering, University of Pavia, Via Ferrata 5, I-27100 Pavia, Italy}

\author[d,e]{G.~F.~Benfratello}
\author[d,e]{S.~Bettarini}
\author[e]{F.~Bosi}
\author[d,e]{G.~Casarosa}
\author[e]{L.~Corona}
\author[d,e]{F.~Forti}
\author[e]{A.~Gabrielli}
\author[e]{M.~Massa}
\author[d,e]{L.~Massaccesi}
\author[e]{M.~Minuti}
\author[e]{A.~Moggi}
\author[d,e]{G.~Rizzo}
\author[e]{M.~Rovini}
\author[e]{A.~Taffara}

\affiliation[d]{Dipartimento di Fisica “E. Fermi”, Universit\`a di Pisa, L.go B. Pontecorvo 3, I-56127 Pisa, Italy}
\affiliation[e]{INFN Sezione di Pisa, L.go B. Pontecorvo 3, I-56127 Pisa, Italy}

\author[f]{M.~Barbero}
\author[f]{P.~Barrillon}
\author[f]{R.~Boudagga} % to be removed after 1st OBELIX-1 publication
\author[f]{P.~Breugnon}
\author[f]{D.~Fougeron}
\author[f]{P.~Pangaud}
\author[f]{J.~Serrano}
\author[f]{V.~Vobbilisetti}
\author[f]{D.~Xu}

\affiliation[f]{Aix Marseille Univ, CNRS/IN2P3, CPPM, Marseille,  France}

\author[g]{D.~Auguste}
\author[g]{J.~Bonis}
\author[g]{Y.~Peinaud}
\author[g]{M.~Winter}

\affiliation[g]{Laboratoire de Physique des 2 infinis Ir\`ene Joliot-Curie – IJCLab, Université Paris-Saclay, CNRS/IN2P3, IJCLab, 91405 Orsay, France}

\author[h]{J.~Baudot}
\author[h]{G.~Bertolone}
\author[h]{A.~Dorokhov}
\author[h]{G.~Dujany}
\author[h]{L.~Federici}
\author[h]{C.~Finck}
\author[h]{A.~Himmi}
\author[h]{C.~Hu-Guo}
\author[h]{A.~Kumar}
\author[h]{M.~Maushart}
\author[h]{F.~Morel}
\author[h]{H.~Pham}
\author[h]{I.~Ripp-Baudot}
\author[h]{R.~Sefri}
\author[h]{P.~Stavroulakis}
\author[h]{I.~Valin}

\affiliation[h]{Universit\'e de Strasbourg, CNRS, IPHC UMR 7178, F-67000 Strasbourg, France}

\author[i]{F.~Bernlochner}
\author[i]{C.~Bespin}
\author[i]{J.~Dingfelder}
\author[i]{T.~Kishishita}
\author[i]{H.~Krüger}
\author[i]{R.~Partzsch}
\author[i]{L.~Schall}
\author[i]{A.~Ulm}
\author[i]{M.~Vogt}
\author[i]{A.~Walsemann}

\affiliation[i]{Physikalisches Institut, Rheinische Friedrich-Wilhelms-Universität Universität Bonn, Nussallee 12, 53115 Bonn, Germany}

\author[j]{M.~Karagounis}

\affiliation[j]{University of Applied Sciences and Arts Dortmund, Sonnenstraße 96-100, 44139 Dortmund, Germany}

\author[k]{Y.~Buch}
\author[k]{A.~Frey}
\author[k]{B.~Schwenker}
\author[k]{M.~Schwickardi}

\affiliation[k]{II. Physikalisches Institut, Georg-August-Universität Göttingen, Friedrich-Hund-Platz 1, 37077 Göttingen, Germany}

\author[l,m]{K.~Hara}
\author[l,m]{D.~Jeans}
\author[l,m]{K.~R.~Nakamura}
\author[l,m]{Y.~Okazaki}

\affiliation[l]{High Energy Accelerator Research Organization (KEK), Tsukuba 305-0801, Japan}
\affiliation[m]{The Graduate University for Advanced Studies (SOKENDAI), Hayama 240-0193, Japan}

\author[n]{T.~Higuchi}

\affiliation[n]{Kavli Institute for the Physics and Mathematics of the Universe (WPI), University of Tokyo, Kashiwa-no-ha 5-1-5, Kashiwa 277-8583, Japan}

\author[o]{Y.~Onuki}
\author[o]{S.~Wang}

\affiliation[o]{Department of Physics, University of Tokyo, Hongo 7-3-1, Tokyo 113-0033, Japan}

\author[p]{C.~Castro}
\author[p]{J.~Iddon}
\author[p]{C.~Lacasta}
\author[p]{C.~Marinas}
\author[p]{D.~Galacho}
\author[p]{K.~Salamatin}
\author[p]{S.~Vico}

\affiliation[p]{Instituto de Fisica Corpuscular (IFIC), CSIC-UV, Catedratico Jose Beltran, 2. E-46980 Paterna, Spain}

\author[q]{A.~Bevan}
\author[q]{M.~Bona}
\author[q]{D.~Howgill}

\affiliation[q]{School of Physical and Chemical Sciences, Department of Physics and Astronomy, Queen Mary University of London, 327 Mile End Road, London, E1 4NS, United Kingdom}

\author[r]{W.~ Song}
\author[r]{J.~Gong}
\author[r]{X.~Gao}

\affiliation[r]{College of Physics, Jilin University, 2699 Qianjin Street, Changchun, Jilin, China}

\author[s]{A.~Fernandez~Prieto}
\author[s]{A.~Gallas~Torreira}

\affiliation[s]{Universidade de Santiago de Compostela, 2010 Instituto Galego de Física de Altas Enerxías (IGFAE), Colexio de San Xerome, PZ Obradoiro, S/N. E-15782 Santiago de Compostela, Spain }

\note[*]{Corresponding author.}
\emailAdd{roberto.russo@oeaw.ac.at}

\abstract{%
The Belle~II experiment at the SuperKEKB $e^+e^-$ collider currently holds the world luminosity record of 5.3$\times$10$^{34}$~cm$^{-2}$s$^{-1}$, with a target of 6$\times$10$^{35}$~cm$^{-2}$s$^{-1}$ after a major upgrade of the interaction region during Long Shutdown~2 (2032--2034).
To cope with the resulting increase in beam backgrounds and to adapt to the new interaction region geometry, the existing PXD and SVD detectors will be replaced by a new, fully pixelated vertex detector (VTX) consisting of five layers instrumented with the OBELIX (Optimized BELle~II pIXel sensor) depleted monolithic active pixel sensor (MAPS).
The first prototype, OBELIX-1, was submitted for fabrication in May~2026. It inherits the pixel cell and column-drain readout architecture from TJ-Monopix2 — a MAPS prototype for the ATLAS ITk upgrade fabricated in the TowerJazz 180~nm CMOS modified process — while introducing a fully redesigned digital periphery tailored to the Belle~II trigger system. Key new functionalities include a two-stage trigger memory able to handle hit rates up to 120~MHz/cm$^2$, a Peripheral Time-to-Digital (PTD) converter enabling sub-3~ns hit time resolution, and a Track Trigger Transmission (TTT) module providing low-latency coarse-granularity hit streaming for the Level-1 trigger.
}


\begin{document}
\maketitle

%--------------------------------------------------------------------
\section{Introduction}
\label{sec:intro}
%--------------------------------------------------------------------

The Belle~II experiment~\cite{belleii_tdr} is a high-luminosity $B$-factory operating at the SuperKEKB collider~\cite{superkekb} at KEK, Tsukuba, Japan, where 7~GeV electrons collide with 4~GeV positrons at the $\Upsilon(4S)$ resonance to pursue precision measurements and searches for new physics beyond the Standard Model at the intensity frontier.
SuperKEKB holds the world record for instantaneous luminosity at a particle accelerator, 5.319$\times$10$^{34}$~cm$^{-2}$s$^{-1}$, with Belle~II having accumulated a total of 914~fb$^{-1}$ of data by June~2026.
The accelerator's target peak luminosity of 6$\times$10$^{35}$~cm$^{-2}$s$^{-1}$ requires major modifications of the interaction region, including upgraded superconducting quadrupole magnets located $\sim$100~mm closer to the collision point than in the current configuration.

The present Belle~II vertex detector (VXD) is composed of two layers of DEPFET-based silicon pixel sensors (PXD)~\cite{pxd} at radii of 14 and 22~mm, and four layers of double-sided silicon strip detectors (SVD) at radii from 39 to 135~mm~\cite{svd}, covering the polar angle range 17$^\circ$--150$^\circ$ with an overall material of $\sim$3.5\%~X$_0$.
The baseline geometry of the new interaction region after the machine upgrade is incompatible with the VXD: the acceptance in the forward direction is reduced from 17$^\circ$ to 22$^\circ$, and the beam background hit rates expected at the target luminosity will exceed the VXD's tolerable levels.
A new vertex detector is therefore required, and its installation is planned during the Long Shutdown~2 (LS2) period, foreseen in 2032--2034.

%--------------------------------------------------------------------
\section{The VTX upgrade project}
\label{sec:vtx}
%--------------------------------------------------------------------

\begin{figure}[htbp]
  \centering
  \includegraphics[width=0.52\textwidth]{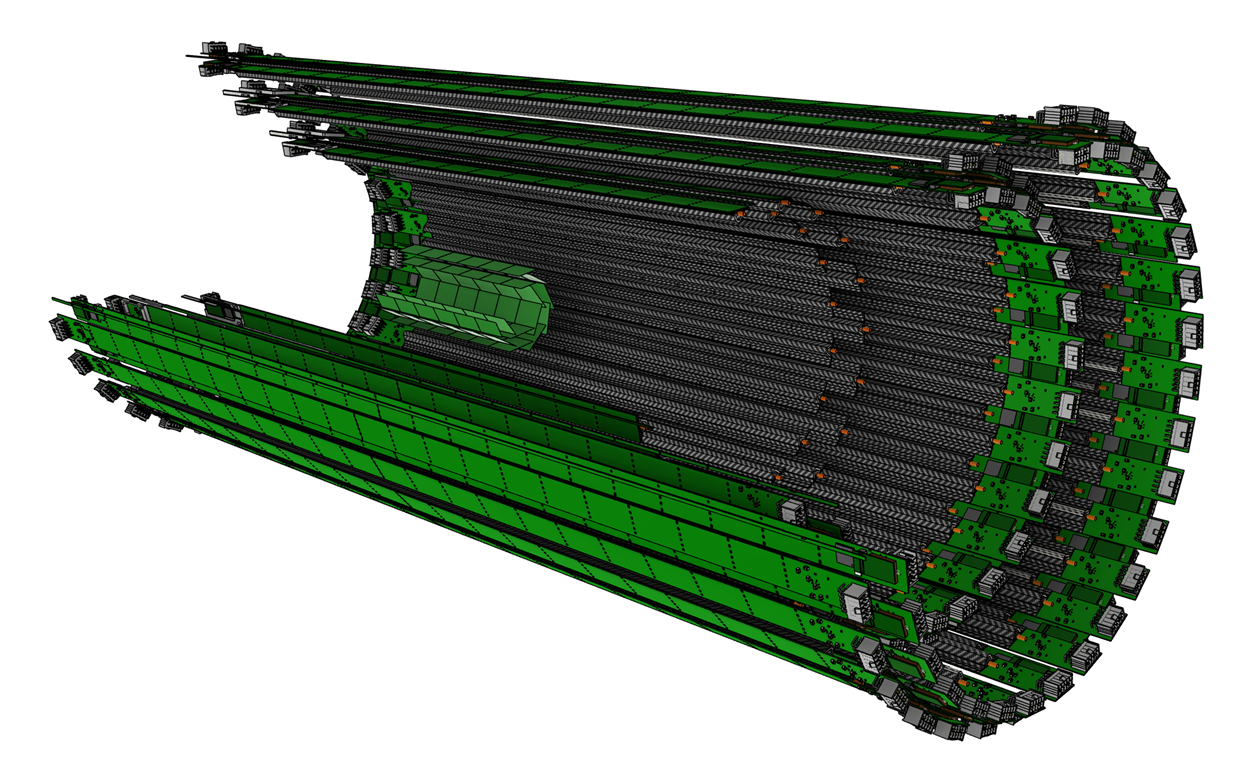}
  \hfill
  \includegraphics[width=0.44\textwidth]{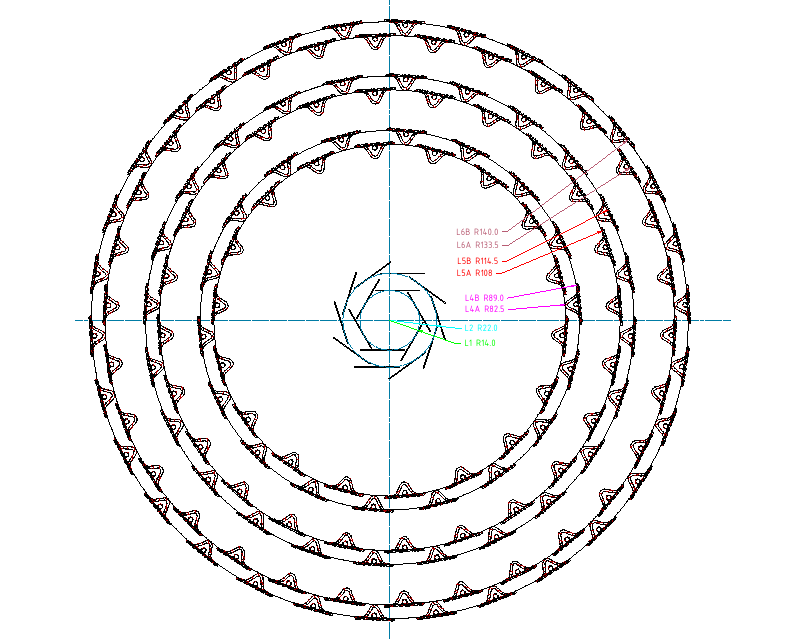}
  \caption{Schematic view (left) and cross-sectional view (right) of the VTX detector.}
  \label{fig:vtx_view}
\end{figure}

The proposed new vertex detector (VTX)~\cite{vtx_cdr} consists of five layers arranged at radii from 14~mm to 140~mm around the beam pipe, fully instrumented with the OBELIX sensor, the CMOS monolithic active pixel sensor (MAPS) developed for the VTX upgrade. The detector design must satisfy the following key requirements: a hit rate tolerance up to 120~MHz/cm$^2$, with peaks up to 600~MHz/cm$^2$ during beam injection, a spatial resolution better than 15~$\mu$m, a trigger rate of 30~kHz with up to 10~$\mu$s latency, a radiation tolerance of 100~Mrad TID and 5$\times$10$^{14}$~1~MeV~$n_\text{eq}$/cm$^2$ NIEL over ten years of operation in the innermost layer, and an overall material budget $\lesssim$3\%~X$_0$, requiring operation at room temperature to reduce cooling services. The detector geometry is shown in Figure~\ref{fig:vtx_view}.

\noindent The five layers are grouped into two sub-detectors with distinct mechanical designs to minimise material. The two innermost layers form the \emph{iVTX} (inner VTX): they adopt an ``all-silicon'', wafer-scale approach in which four consecutive OBELIX chips are diced from the same processed wafer, with single-side power and data transfer via a Redistribution Layer on the sensor's active face, and passive cooling provided by a thermo-pyrolytic graphite sheet linked to actively cooled end-blocks, targeting $\lesssim$0.3\%~X$_0$ per layer. The three outer layers form the \emph{oVTX} (outer VTX): thinned OBELIX sensors are mounted on lightweight carbon-fibre support structures equipped with a liquid-cooled cold plate in direct contact with the sensors, targeting $\lesssim$0.8\%~X$_0$ per layer.

%--------------------------------------------------------------------
\section{The OBELIX chip design}
\label{sec:obelix}
%--------------------------------------------------------------------

The \textit{OBELIX} - Optimized BELle~II pIXel sensor - chip design is derived from the TJ-Monopix2 prototype, described in Section~\ref{subsec:TJMP2}, which already satisfies most of the VTX requirements, and extends it with the new functionalities described in Section~\ref{subsec:arch}.

\subsection{TJ-Monopix2 as the OBELIX forerunner}
\label{subsec:TJMP2}

The TJ-Monopix2 chip~\cite{monopix2} is a MAPS prototype developed for the ATLAS ITk upgrade, implemented in the TowerJazz 180~nm CMOS technology with the modified ``with-gap'' process. This process introduces a low-dose $n$-type implant underneath the collection diode, with gaps at the pixel border, to fully deplete the sensitive volume and strengthen the lateral electric field at the pixel boundary, thereby improving radiation hardness and charge collection efficiency~\cite{modified_w_gap}.

\begin{figure}[htbp]
  \centering
  \includegraphics[width=0.48\textwidth]{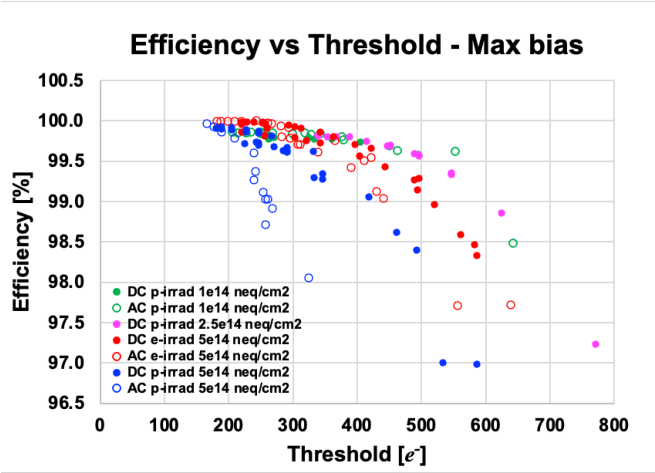}
  \hfill
  \includegraphics[width=0.48\textwidth]{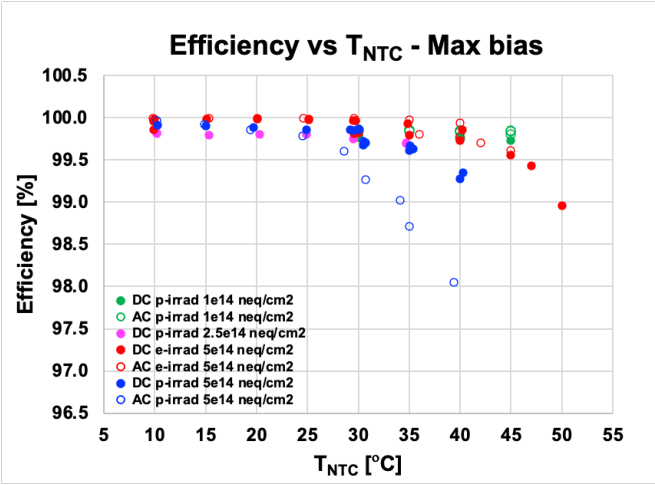}
  \caption{Detection efficiency as a function of threshold (left) and temperature (right) for irradiated sensors with DC-coupled (filled markers) and AC-coupled (open markers) front-ends (from~\cite{TJ_MP2_figures}).}
  \label{fig:TJ-MP2_tb_results}
\end{figure}

\noindent The evaluation of TJ-Monopix2 was crucial for the OBELIX design. Sensors were tested before and after proton irradiation up to 5$\times$10$^{14}$~1~MeV~$n_\text{eq}$/cm$^2$~NIEL, comparing the four in-pixel analog front-end variants, which differ in amplifier topology and input coupling (AC or DC).
Key results include stable operating thresholds of $\sim$200~e$^-$ (non-irradiated) and $\sim$250~e$^-$ (at maximum NIEL fluence), with an equivalent noise charge of $\sim$7~e$^-$ (non-irradiated) and $\sim$30~e$^-$ (at maximum NIEL fluence), and a detection efficiency $>99\%$ up to 40~$^\circ$C for the DC-coupled front-end of the most heavily irradiated sensor~\cite{TJ_MP2_figures}.
The beam-test results shown in Figure~\ref{fig:TJ-MP2_tb_results} confirmed the superior performance of the DC-coupled cascoded variant, leading to its selection for the OBELIX pixel matrix.

\subsection{OBELIX-1 architecture and features}
\label{subsec:arch}

OBELIX-1 features a pixel matrix of 464$\times$896 square pixels with a 33.04~$\mu$m pitch, giving an overall chip area of $30.146\times18.790$~mm$^2$.
The pixel cell and column-drain (token-ring) readout architecture are inherited from TJ-Monopix2: each pixel includes the DC-coupled cascoded front-end, a 3-bit local threshold-adjustment DAC, and a 7-bit Time-over-Threshold (ToT) encoder. The time-stamping clock runs at 21.2~MHz, corresponding to a 47~ns period.
The timing clock drivers were redesigned to suppress threshold oscillations correlated with the clock phase observed in TJ-Monopix2~\cite{BCID_cross_talk}, and a new powering scheme based on an on-chip LDO voltage regulator was introduced to compensate for voltage drops along the long supply rails in ladder-scale routing~\cite{LDO_paper}.

\noindent The newly redesigned digital periphery of OBELIX-1 introduces three key features:
a \emph{Trigger Unit (TRU)} enabling triggered readout compatible with the Belle~II trigger system;
a \emph{Peripheral Time-to-Digital (PTD)} module for fine time-stamping at low particle rate;
a \emph{Track Trigger Transmission (TTT)} module for real-time coarse-granularity hit streaming to the Belle~II Level-1 trigger.

\subsubsection{Trigger Unit}
\label{subsec:tru}

\begin{figure}[htbp]
  \centering
  \includegraphics[width=0.43\textwidth]{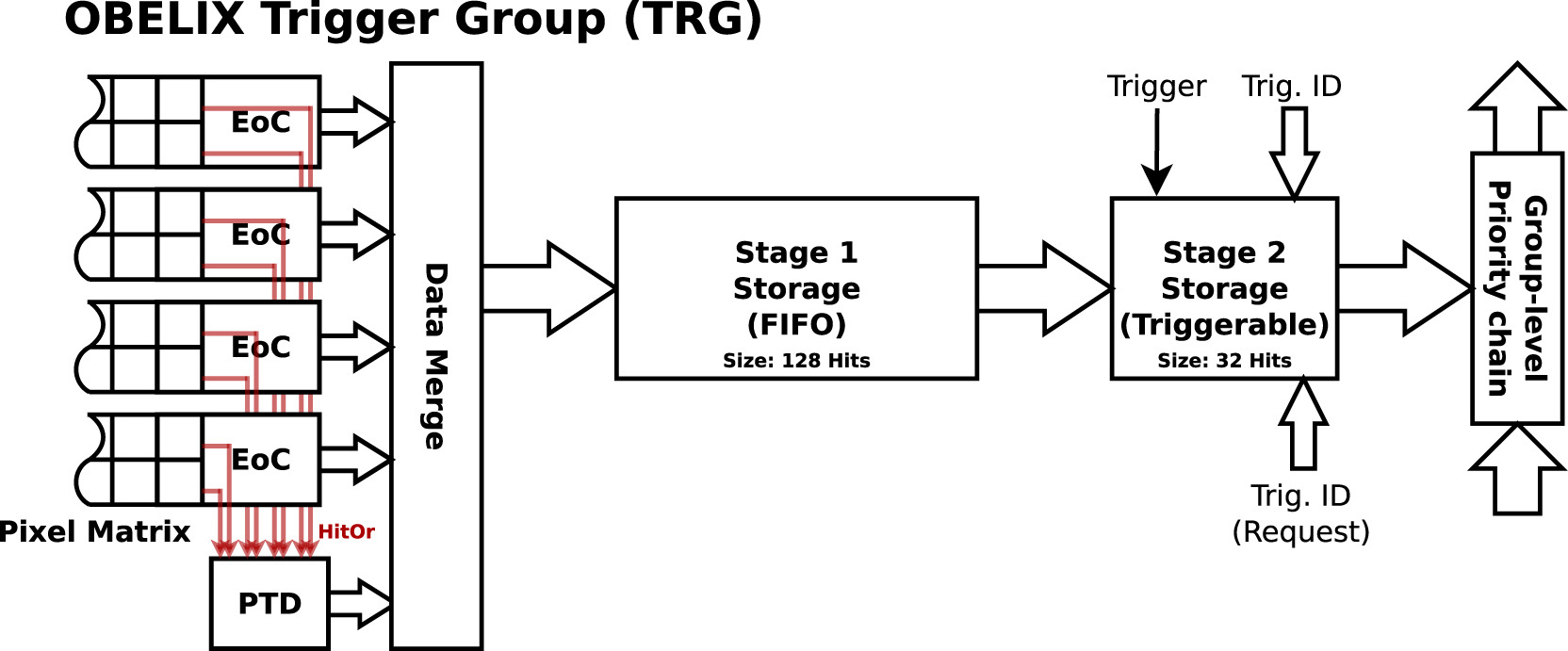}
  \hfill
  \includegraphics[width=0.56\textwidth]{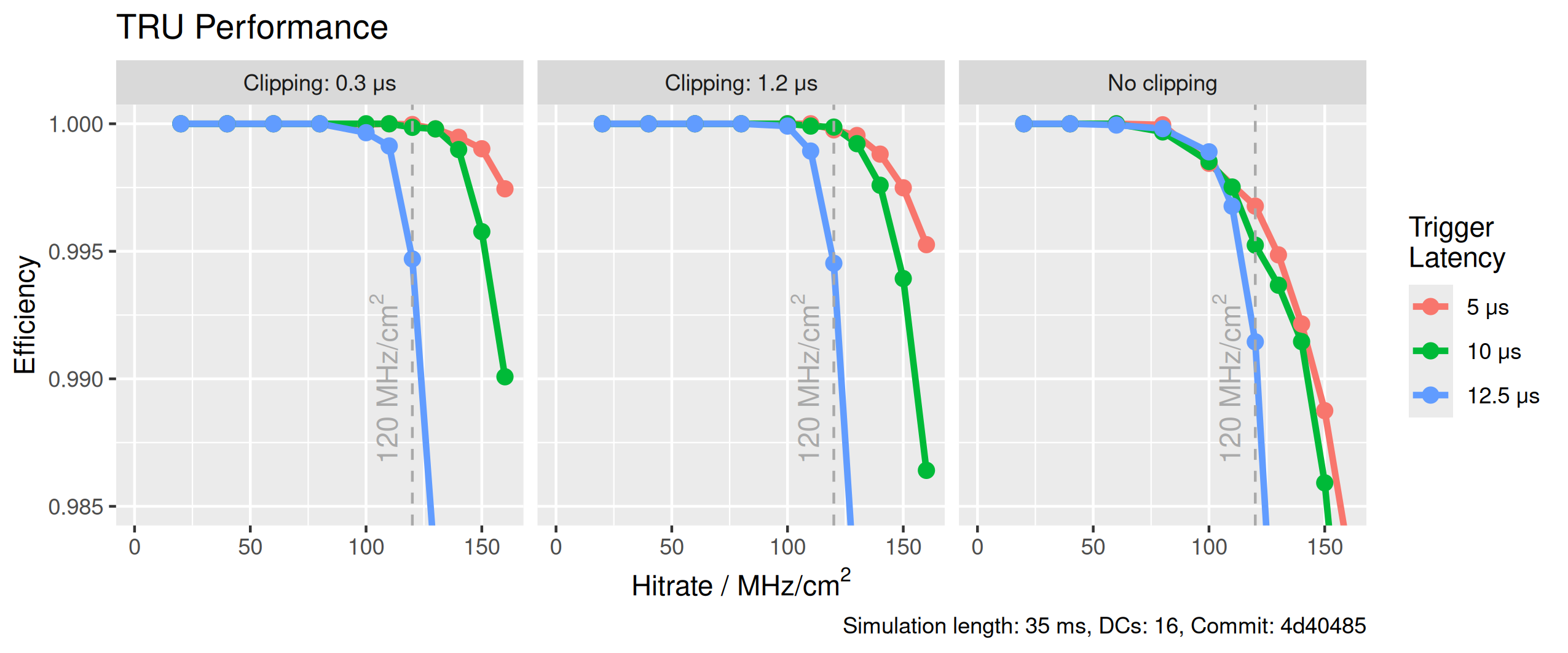}
  \caption{Left: schematic of one Trigger Group, showing the two-stage memory architecture, the connection to end-of-column circuits, and the PTD module. Right: simulated trigger efficiency as a function of hit rate for different trigger latencies and ToT clipping settings (from~\cite{tru_nima}).}
  \label{fig:TRG_perf}
\end{figure}

The Trigger Unit is the central new addition to the OBELIX digital periphery with respect to TJ-Monopix2. It enables efficient triggered readout in the high-occupancy Belle~II environment. The TRU comprises 112 Trigger Groups (TRGs), each connected to 4 double columns sharing an end-of-column circuit. Each TRG, illustrated in Figure~\ref{fig:TRG_perf} (left), implements a two-stage memory: a Stage~1 FIFO of 128 slots implemented in SRAM cells, which buffers hit data while the trigger decision is pending, followed by a Stage~2 memory of 32 slots that stores hits with an associated trigger ID.
Timestamp-associative logic in Stage~2 compares the leading-edge timestamp of each hit with the trigger time delayed by the trigger latency; matched hits are forwarded to the Transmission Unit.

\noindent The TRU is designed to sustain the target average hit rate of 120~MHz/cm$^2$ with a trigger rate of 30~kHz and a maximum trigger latency of 10~$\mu$s. Performance simulations demonstrate a trigger efficiency above 99.5\% even in the worst case of no Time-over-Threshold clipping~\cite{tru_nima}, as shown in Figure~\ref{fig:TRG_perf} (right).

\subsubsection{Peripheral Time-to-Digital converter}
\label{subsec:ptd}

\begin{figure}[htbp]
  \centering
  \includegraphics[width=0.45\textwidth]{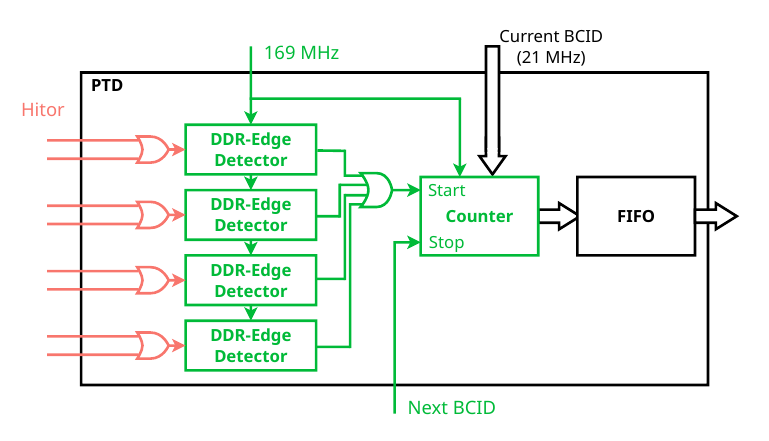}
  \caption{Internal structure of the PTD module within a Trigger Group, showing the DDR edge detectors, start/stop counter acting as TDC, and FIFO (from~\cite{ptd_thesis}).}
  \label{fig:ptd}
\end{figure}

\noindent The PTD converter is an optional precision timing feature integrated within each Trigger Group~\cite{ptd_thesis}.
It exploits the \emph{HitOr} signal — the logical OR of all pixel discriminator outputs along a column — which is routed to Edge Detectors (EDs) at the column periphery. The PTD samples the HitOr signals from four EDs (covering 8 columns) using a 169.7~MHz double-data-rate (DDR) clock, achieving a time binning of 2.95~ns. This enables hit timestamps with sub-3~ns resolution (Figure~\ref{fig:ptd}), far exceeding the 47~ns coarse-timestamp granularity of the matrix clock. The fine timestamp can be used offline to tag VTX hits with the reconstructed track time, enabling improved beam-background rejection.
However, the PTD increases power consumption and can associate only one hit per TRG per clock cycle, limiting its applicability at high occupancy. It will therefore be enabled only in the three outer oVTX layers, where the hit rate is sufficiently low ($\lesssim$10~MHz/cm$^2$).

\subsubsection{Track Trigger Transmission module}
\label{subsec:ttt}

\begin{figure}[htbp]
  \centering
  \includegraphics[width=0.52\textwidth]{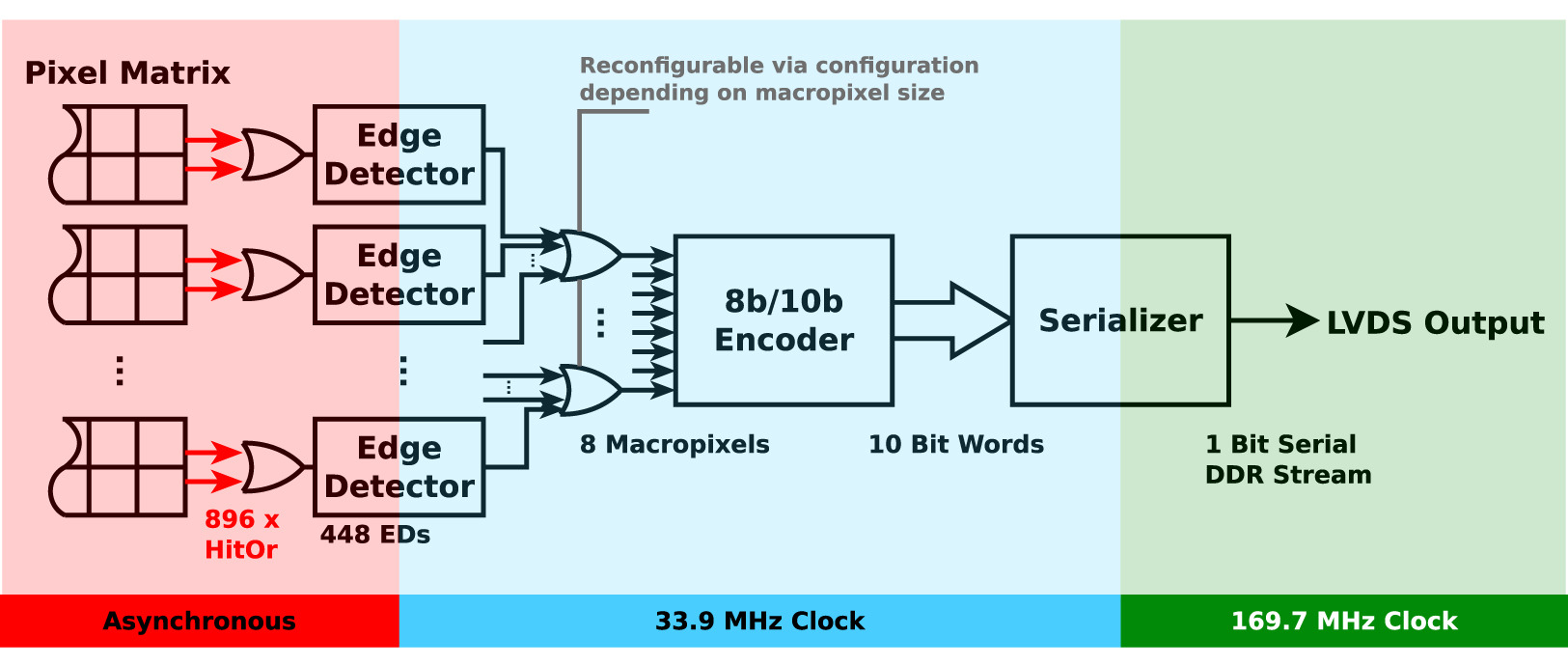}
  \caption{Block diagram of the TTT module with the macropixel grouping scheme (from~\cite{ttt_nima}).}
  \label{fig:ttt}
\end{figure}

\noindent The TTT module provides low-latency streaming of coarse-granularity hit information from OBELIX to the Belle~II Level-1 trigger system~\cite{ttt_nima}. It groups the ED outputs from multiple trigger groups into \emph{macropixels}, with a configurable granularity of 2, 4, or 8 macropixels per chip, transmitting a binary hit signal over a dedicated LVDS output line independent of the normal chip data path (Figure~\ref{fig:ttt}). The EDs are clocked at 33.9~MHz; the total transmission latency — including 3 clock cycles (88.5~ns) plus the HitOr propagation time ($\sim$42~ns, measured in TJ-Monopix2) — is well within the requirements for real-time track-finding in FPGAs. Hit patterns from adjacent chips can be compared to predefined templates to identify tracks at the L1 stage, contributing to the Belle~II trigger decision. Like the PTD, the TTT will be enabled only in the oVTX layers.

\subsubsection{Power consumption}
\label{subsec:power}

\begin{figure}[htbp]
  \centering
  \begin{minipage}[c]{0.35\textwidth}
    \centering
    \small
    \vspace{4pt}
    \begin{tabular}{lcc}
      \hline
      Contribution & An. (mW) & Dig. (mW) \\
      \hline
      Pixel matrix            & 432 &   7.5 \\
      Periphery               &  59 & 550\phantom{.0} \\
      Pads                    &   0 &  18\phantom{.0} \\
      Pass transistor (@ 2~V) &  50 &  64\phantom{.0} \\
      \hline
      \textbf{Total}          & \textbf{541} & \textbf{640\phantom{.0}} \\
      \hline
    \end{tabular}
    \captionof{table}{Estimated power consumption of OBELIX-1 at 120~MHz/cm$^2$ hit rate. The digital periphery includes the clock driver buffers.}
    \label{tab:power}
  \end{minipage}
  \hfill
  \begin{minipage}[c]{0.51\textwidth}
    \centering
    \includegraphics[width=\textwidth]{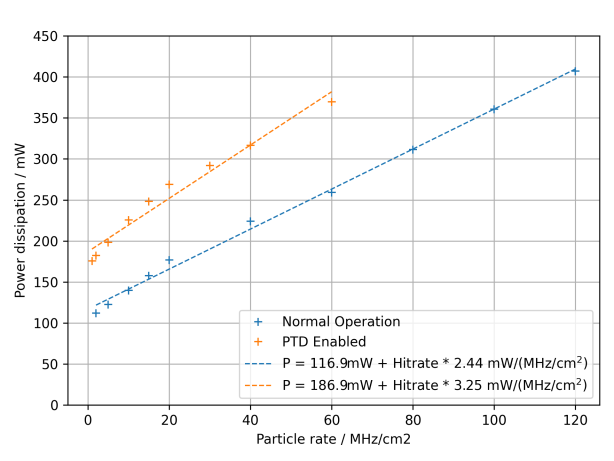}
    \caption{Simulated digital periphery power dissipation as a function of particle hit rate, for normal operation and with the PTD enabled.}
    \label{fig:power_dp}
  \end{minipage}
\end{figure}

Table~\ref{tab:power} and Figure~\ref{fig:power_dp} summarize the estimated power consumption of an OBELIX-1 chip operating in the innermost VTX layer, where an average hit rate of 120~MHz/cm$^2$ is expected. The analog power is dominated by the static contribution of the pixel matrix. The digital periphery power depends on the particle rate: at 120~MHz/cm$^2$ it is estimated to be about 550~mW, including static contribution of the clock driver buffers. Figure~\ref{fig:power_dp} also illustrates the additional power drawn when the PTD is enabled, motivating its restriction to the outer, liquid-cooled, oVTX layers. Summing all contributions, the total estimated power dissipation of a chip operating in the innermost layer is $\sim$1180~mW, which, accounting for a chip area of 5.66~cm$^2$, corresponds to an average power density of $\sim$210~mW/cm$^2$, roughly compatible with the design requirement of $\lesssim$200~mW/cm$^2$.

%--------------------------------------------------------------------
\section{Conclusions}
\label{sec:conclusions}
%--------------------------------------------------------------------

The Belle~II VTX upgrade will replace the current VXD with a fully pixelated five-layer detector based on the OBELIX MAPS, designed to operate at the unprecedented beam background rates and within the tight material budget required for the target luminosity of 6$\times$10$^{35}$~cm$^{-2}$s$^{-1}$.
The first prototype, OBELIX-1, was submitted for fabrication in May~2026 and is now available for testing. Its pixel cell and readout architecture are inherited from the validated TJ-Monopix2 forerunner, while its fully redesigned digital periphery introduces the functionalities demanded by Belle~II: a two-stage triggered readout sustaining 120~MHz/cm$^2$ hit rates with $>$99.5\% efficiency; a Peripheral Time-to-Digital converter providing sub-3~ns time resolution for offline background rejection in the outer layers; and a Track Trigger Transmission module enabling low-latency coarse hit streaming to the Belle~II Level-1 trigger.
In parallel with the OBELIX-1 characterisation campaign, the design of the final production sensor, OBELIX-2, has already been kick-started, with submission planned for early~2029 and detector installation targeted for LS2 (2032--2034).

\acknowledgments

This work has received support from the European Union’s Horizon 2020 Research and Innovation programme under Grant Agreements No. 101004761 (AIDAinnova), Multilateral Scientific and Technological Cooperation in the Danube Region (MULT 03/23),
Horizon 2020 ERC-Consolidator Grant No. 819127,
TY-FJPPN (Toshiko Yuasa-France Japan Particle Physics Network), the MCIU with funding from the European Union NextGenerationEU (PRTR-C17.I01). 
This work has received financial support from the Severo Ochoa project CEX2023-001292-S funded by MICIU/AEI, State Secretariat for Telecommunications and Digital Infrastructure with reference TSI-069100-2023-0012, State Agency for Research of the Spanish Ministry of Science, Innovation and Universities through Grant No. PID2024-156645NB-C21.
%Generalitat Valenciana (GVANEXT), Project ASFAE/2022/016. 
The measurements leading to these results have been performed at the Test Beam Facility at DESY Hamburg (Germany), a member of the Helmholtz Association (HGF), and received support from the CYRC\'e member of the France Life Imaging network (ANR-11-INBS-0006). 

\bibliographystyle{JHEP}
\bibliography{biblio}

\end{document}